\pdfoutput=1
\documentclass[aps,prl,reprint,superscriptaddress,nofootinbib,floatfix,longbibliography]{revtex4-2}
\usepackage{amsmath,amssymb}
\usepackage{graphicx}
\usepackage{xcolor}
\usepackage[colorlinks=true,linkcolor=blue!50!black,urlcolor=blue!50!black,citecolor=blue!50!black]{hyperref}
\usepackage{amsthm}
\newtheoremstyle{statement}{0.5\baselineskip}{0.5\baselineskip}{}{}{\bfseries}{.}{0.5em}{\thmname{#1}\thmnumber{ #2}\thmnote{ (#3)}}
\theoremstyle{statement}
\newtheorem{theorem}{Theorem}
\newtheorem{proposition}{Proposition}
\newcommand{\Z}{\mathbb{Z}}

\begin{document}

\title{Integer slopes restore Luttinger's count in incommensurate metals}

\author{Po-Shen Hsin}
\email[Contact author: ]{po-shen.hsin@kcl.ac.uk}
\affiliation{Department of Mathematics, King's College London, Strand, London WC2R 2LS, UK}
\date{30 December 2026}

\begin{abstract}
A density wave of period $N$ constrains the Fermi volume only modulo $1/N$, so Luttinger's count loses its predictive power as $N$ grows. It regains it along a family of metals whose wavevector varies. Counts at neighboring commensurate wavevectors force integer slopes on the chords of filling minus volume, and below a sharp bound on its rate of change, which grows with the periods, two counts fix those reached by mediants; no spectral gap is needed. At sharp orbit junctions the orbit geometry gives the integer slope. Simulated quantum oscillations and a blind benchmark support the rule.
\end{abstract}
\maketitle

Luttinger's theorem is one of the few exact statements about the Fermi surface of an interacting metal. In a Fermi liquid with charge conservation and lattice translations, the filling $\nu$ per unit cell and spin species and the volume $V$ enclosed by the Fermi surface, in units of the Brillouin zone, agree up to an integer~\cite{Luttinger,Oshikawa}, $\nu-V\in\Z$. We call this relation the \emph{count}. A density wave weakens it. If the wave has a period of $N$ lattice constants, the unit cell is $N$ times larger and the zone $N$ times smaller~\cite{ACD}, and in units of the original zone the count fixes the Fermi volume only modulo $1/N$. As $N$ grows the allowed volumes become dense. This is the situation of the rare-earth tritellurides~\cite{Ru2008,Malliakas} and of charge order in underdoped cuprates~\cite{BlancoCanosa,Huecker}. Can the count remain predictive in a metal without a finite unit cell?

In this Letter we show that it can if the wavevector varies: the constraint is on a family of metallic states and not on a single one. (i) \emph{Arithmetic rigidity.} Counts at neighboring commensurate wavevectors force an integer slope on the chord of filling minus volume, and a bounded rate of change confines this deficit to branches with integer labels, within a sharp bound (Theorem~\ref{thm:main}). (ii) \emph{Completion.} Below a sharp threshold, which grows with the periods, two counts determine every count reached from them by mediants (Theorem~\ref{thm:completion}). (iii) \emph{Geometry.} A complete signed sum of resolved orbits inherits the commensurate count up to a controlled reconstruction error (Proposition~\ref{prop:recon}), and for sharp junctions the geometry of closed orbits gives the integer slope itself, without a gap or a slope bound (Proposition~\ref{prop:sharp}). In simulated quantum oscillations the signed sum has integer slopes although the single pockets do not, and in a blind benchmark 205 of 211 resolved predictions are confirmed. Proofs are in the End Matter; statements with measured errors and further tests are in a companion paper~\cite{Long}.

\begin{figure*}[t]
\includegraphics[width=\textwidth]{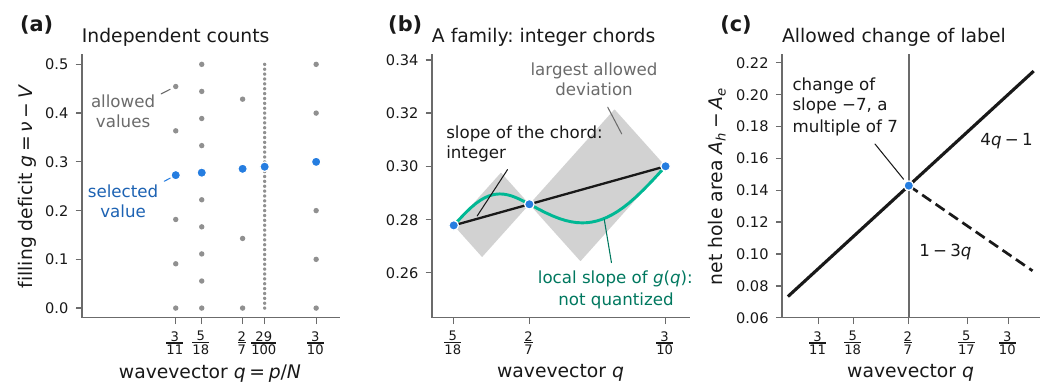}
\caption{How a family restores the count. (a) At each commensurate wavevector $q=p/N$ alone, the count allows every multiple of $1/N$ for the deficit $g=\nu-V$. (b) The counts force integer slopes on the chords between Farey neighbors, here $5/18$, $2/7$ and $3/10$; a bounded slope restricts the integers and confines $g$ between the samples to the shaded envelope, drawn for $K=4$. The curve is one allowed function. (c) At a sampled wavevector $r/s$ the slopes of the two chords differ by a multiple of $s$: the two branches for the net hole area of the tritellurides per bilayer and spin meet at $2/7$ and differ in slope by 7. Schematic illustration of Theorem~\ref{thm:main}. Also in Ref.~\cite{Long}.}
\label{fig:concept}
\end{figure*}

\emph{The rule.} Let $q$ be the wavevector in units of the reciprocal-lattice vector, so that a commensurate wave of period $N$ has $q=p/N$ in lowest terms, and let $V=A_e-A_h$ be the signed Fermi area per spin of a two-dimensional metal, electron pockets minus hole pockets. We follow the \emph{deficit} $g(q)=\nu-V$. At $q=p/N$ the count makes it a multiple of $1/N$, $g(p/N)=a/N$. Take two commensurate wavevectors $p/N<p'/N'$ with $p'N-pN'=1$. Such \emph{Farey neighbors}~\cite{HardyWright} are $1/NN'$ apart, so that the chord between the two values of $g$ has an integer slope (Fig.~\ref{fig:concept}),
\begin{equation}
\frac{g(p'/N')-g(p/N)}{p'/N'-p/N}=a'N-aN'\in\Z .
\label{eq:chord}
\end{equation}
A bounded rate of change restricts the allowed integers. The sampled deficits then lie on straight \emph{branches} with integer labels,
\begin{equation}
g_c(q)=c_0+c\,q ,\qquad c_0,c\in\Z ,
\label{eq:rule}
\end{equation}
and between the samples $g$ deviates from the branch by at most a sharp bound [Eq.~(\ref{eq:finite})]. For insulators such integers are the gap labels of a quasiperiodic Hamiltonian~\cite{Bellissard,Kunz}, and the arithmetic of the chords goes back to Wannier's labeling of the Hofstadter gaps~\cite{Wannier78,CMM}. Interactions cannot change the labels of a gap~\cite{EHPG}, and its authors remark that an analogue for metals might be possible with the anomaly formulation of the count~\cite{ETS}, the case taken up here. Equation~(\ref{eq:rule}) is no quantization law for a single wavevector: what is quantized is \emph{the slope of a chord} and not the derivative of the measured volume.

\emph{Hypothesis.} Consider a family of metallic states along which $q$ varies continuously, and the signed area $V$ that a measurement resolves, at a resolution fine enough for the gaps that the wave opens at low order and coarse enough to pass through the gaps of high order. We assume (i) a bounded slope, $|g(q)-g(q')|\le K|q-q'|$ with a constant $K>0$, and (ii) the count at a few commensurate wavevectors of low denominator, which we call \emph{sampled}. No count is assumed at any other rational wavevector, and no gap at the Fermi level.

\begin{theorem}[integer branches]
\label{thm:main}
Let $g$ obey (i) on an interval, and let $x_0<\dots<x_m$ be rationals in it, $x_i=p_i/N_i$ in lowest terms, each a Farey neighbor of the next, with $g(x_i)\in\frac1{N_i}\Z$. Then: (a) on each segment there are integers $c_0$ and $c$, with $|c|\le K$, such that $g=c_0+cq$ at its two ends; (b) the slopes on the two sides of $x_i$ differ by a multiple of $N_i$, so that the label cannot change there if $N_i>2\lfloor K\rfloor$; (c) for $x_i\le q\le x_{i+1}$,
\begin{equation}
|g(q)-c_0-cq|\le\frac{K^2-c^2}{2K}\,\frac1{N_iN_{i+1}} ,
\label{eq:finite}
\end{equation}
and the bound is sharp.
\end{theorem}

Between the samples, incommensurate wavevectors included, the deficit thus stays within a distance of the branch that shrinks as the samples are refined.

\begin{theorem}[completion]
\label{thm:completion}
Let $g$ obey (i) on $[x_0,x_1]$, where $x_0=p_0/N_0<x_1=p_1/N_1$ are Farey neighbors with the counts $a_0$ and $a_1$ and the chord slope $c=a_1N_0-a_0N_1$, and let
\begin{equation}
K_{\rm c}=\min_{j=\pm1}\max\big(|c+N_0j|,\,|c-N_1j|\big)\ \ge\ |c|+\min(N_0,N_1) .
\label{eq:Kc}
\end{equation}
If $K<K_{\rm c}$, then wherever between $x_0$ and $x_1$ the count holds it has the value given by the chord, $Ng(p/N)=c_0N+cp$, provided that it holds also at the mediants that lead to $p/N$. The threshold is sharp.
\end{theorem}

As an example, let $g(5/18)=5/18$ and $g(2/7)=2/7$. At $q=7/25$ the count alone allows every multiple of $1/25$. The value $7/25$ lies on the chord, and its neighbors $6/25$ and $8/25$ would need slopes of $-17$ and 19, so that $7/25$ is the only value left if $K<17$. Beyond the inputs the bound must be tighter: at the next neighbor, $3/10$, the slope is one of $\dots,-6,1,8,\dots$, and $g(3/10)=3/10$ follows if $K<6$. This is the central point: where the count at a single wavevector loses its content as the period grows, a pair of counts gains, as long as their integers are still identified.

Counts have errors, from the measurement and from the mismatch of Proposition~\ref{prop:recon} below. If $g(x_i)=a_i/N_i+e_i$ with $|e_i|\le\delta_i$, the integer $a_i$ is identified if $\delta_i<1/(2N_i)$, and an integer $s$ is admitted as the slope of the chord between Farey neighbors with denominators $N$, $N'$ and errors $\delta$, $\delta'$ only if $|s|\le K+NN'(\delta+\delta')$. Applied to the two chords at a mediant, it excludes competing counts there, and the count is forced if only the value on the chord passes~\cite{Long}. The allowance grows with the product of the denominators, so that at fixed errors the completion ends at a finite denominator. The arithmetic returns one of three verdicts at a target: the count is \emph{forced}, or it is left \emph{open} between listed integers, or the inputs \emph{contradict} the slope bound, in which case an assumption is wrong. An extrapolation returns a number in all three cases.

\begin{figure}[t]
\includegraphics[width=0.78\columnwidth]{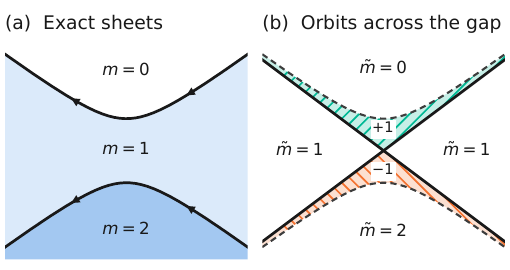}
\caption{Reconnection at an erased junction (Proposition~\ref{prop:recon}); schematic. (a) Two exact sheets approach each other across a gap; $m$ is the number of filled bands, and the arrows have the filled side on the left. (b) The orbits that cross the gap (solid) and the occupation $\tilde m$ that they draw; dashed: the exact sheets. Shaded: the regions with $m-\tilde m=\pm1$, whose areas are the mismatch of Eq.~(\ref{eq:prop}) and enter $\nu-V$ with opposite signs. Also in Ref.~\cite{Long}.}
\label{fig:recon}
\end{figure}

\emph{Which area obeys the count?} The exact reconstructed Fermi area is not the observable. At $q=p/N$ gaps of order up to $N$ cut the Fermi surface, and for irrational $q$ the hierarchy of gaps never ends~\cite{ZhangKivelson}. The area that is measured is coarse-grained. Magnetic breakdown~\cite{Pippard,FalicovStachowiak} carries the electrons across the gaps below some scale and reconnects pieces of different exact sheets into larger orbits (Fig.~\ref{fig:recon} in the End Matter); temperature and disorder limit which of these orbits are resolved.

\begin{proposition}[stability of the signed count under orbit reconnection]
\label{prop:recon}
At $q=p/N$ let $m(\mathbf k)$ be the number of occupied exact bands at the momentum $\mathbf k$ of the reduced zone $T$, and let the measured orbits cross the gaps at erased junctions, which lie in disjoint disks $D_a$ of $T$, and follow the exact sheets elsewhere. If (C1) outside the disks every orbit runs along an exact sheet and every arc of an exact sheet belongs to exactly one orbit, and inside a disk each orbit joins the arc on which it enters to the arc on which it leaves, (C2) every orbit is contractible on $T$, and (C3) each orbit is counted once, with the signed area of its orientation, and nothing else is counted, then the counted area obeys
\begin{equation}
{\rm dist}\Big(\nu-V,\tfrac1N\Z\Big)\le\frac1N\sum_a\big\langle|m-\tilde m|\big\rangle_{D_a} ,
\label{eq:prop}
\end{equation}
where $\tilde m$ is the sum of the winding numbers of the orbits plus the integer that makes it equal to $m$ outside the disks, and $\langle\,\cdot\,\rangle_{D_a}$ is the part of the average over $T$ that comes from the disk $D_a$.
\end{proposition}

Reconnection thus does not destroy the count. It is inherited up to the area that the orbits displace inside the erased junctions, which enters the errors $\delta_i$ above, and it belongs to \emph{the signed sum of the pockets} and not to a single pocket. For an experiment this is a sum rule on an inventory of oscillation frequencies. The number of junctions grows with the period, but the mismatches need not add up: for a wave that acts on one direction of the motion the error is bounded at every wavevector by a function of the resolution alone, given the label of the main gap~\cite{Long}. In this case a finite resolution, and not a long period, makes the incommensurate metal countable.

\begin{figure}[t]
\includegraphics[width=0.78\columnwidth]{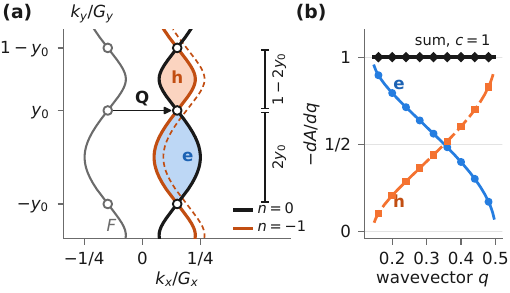}
\caption{The simplest case of Proposition~\ref{prop:sharp}; an illustration, not a test. (a) The band $-2\cos k_x-0.9\cos k_y$ at the chemical potential $-0.9$ has two Fermi sheets that run across the zone. With the junctions of first order retained (circles), here at $q=0.30$, the lifted orbits are an electron pocket (e) of height $2y_0$ and a hole pocket (h) of height $1-2y_0$ between the right sheet ($n=0$) and the left sheet moved by $\mathbf Q$ ($n=-1$; dashed: at a larger $q$). (b) Minus the slope of each signed area against $q$ (lines: $2y_0$ and $1-2y_0$; symbols: finite differences). Neither is an integer; their sum is $c=1$. Also in Ref.~\cite{Long}.}
\label{fig:sharp}
\end{figure}

\emph{Integer slopes from the orbits.} In one limit the slope is computed and not bounded, without a gap or a slope bound: electrons without interaction under one wave of vanishing strength. The orbits are then assembled from arcs of the Fermi contour without the wave, joined at retained junctions by jumps of multiples of the wavevector. If on an interval of $q$ every orbit closes in the extended zone and the set of retained junctions does not change, then at every $q$ of the interval, rational or not (Proposition~\ref{prop:sharp}, End Matter),
\begin{equation}
\nu-V(q)=c_0+c\,q ,\quad c=\sum_{\rm orbits}\sum_i n_i\,\Delta y_i ,\quad c_0,c\in\Z ,
\label{eq:sharp}
\end{equation}
where arc $i$ has been displaced by $n_i$ wavevectors and climbs the height $\Delta y_i$, in units of the reciprocal-lattice vector. The area of a single orbit changes at the rate $-\sum_in_i\Delta y_i$, which need not be an integer (Fig.~\ref{fig:sharp} in the End Matter); the terms of the two points of a retained junction add up to an integer. The geometry thus selects the integer that the arithmetic of Theorem~\ref{thm:main} only allows. Two independent programs find integer $c_0$ and $c$ in all 1683 cases with closed orbits~\cite{Long}. The statement concerns the contour and a chosen set of junctions, which a field realizes only between two breakdown fields that vanish with the wave. At finite wave strength without a persistent gap, tests fixed in advance gave a mixed outcome~\cite{Long}, and that case is open.

\emph{The slope bound.} The predictive power rests on a small $K$ that is justified independently of the counts. Consider one reconstruction regime: the same junctions are erased along the family, no orbit appears, vanishes or opens, and the orbits are contours $E(\mathbf k;q)=\mu(q)$ of resolved bands that depend smoothly on $q$ and have a nonvanishing velocity on the orbits. At fixed filling the smallest constant $K_{\min}$ for (i) then obeys
\begin{equation}
K_{\min}\le\sup_q\frac1{A_{\rm BZ}}\sum_\gamma\oint_\gamma\frac{|\mu'-\partial_qE|}{|\nabla_{\mathbf k}E|}\,dl .
\label{eq:K}
\end{equation}
The right-hand side needs neither a count nor a label. It is finite if the derivatives with respect to $q$, that of $\mu$ included, and the total length of the orbits are bounded along the family and the velocity on the orbits is bounded away from zero, and with interactions as long as the Fermi liquid is stable with a uniform margin, by an estimate with Landau's equation~\cite{Landau56} that is exact in Hartree-Fock and conditional beyond it~\cite{Long}. That these bounds are uniform as the denominators grow is the main physical assumption. In the first model below a numerical evaluation of the right-hand side gives 1.1, a maximum over a grid and no certified bound, against the thresholds 6 and 17 of the example.

\begin{figure*}[t]
\includegraphics[width=0.84\textwidth]{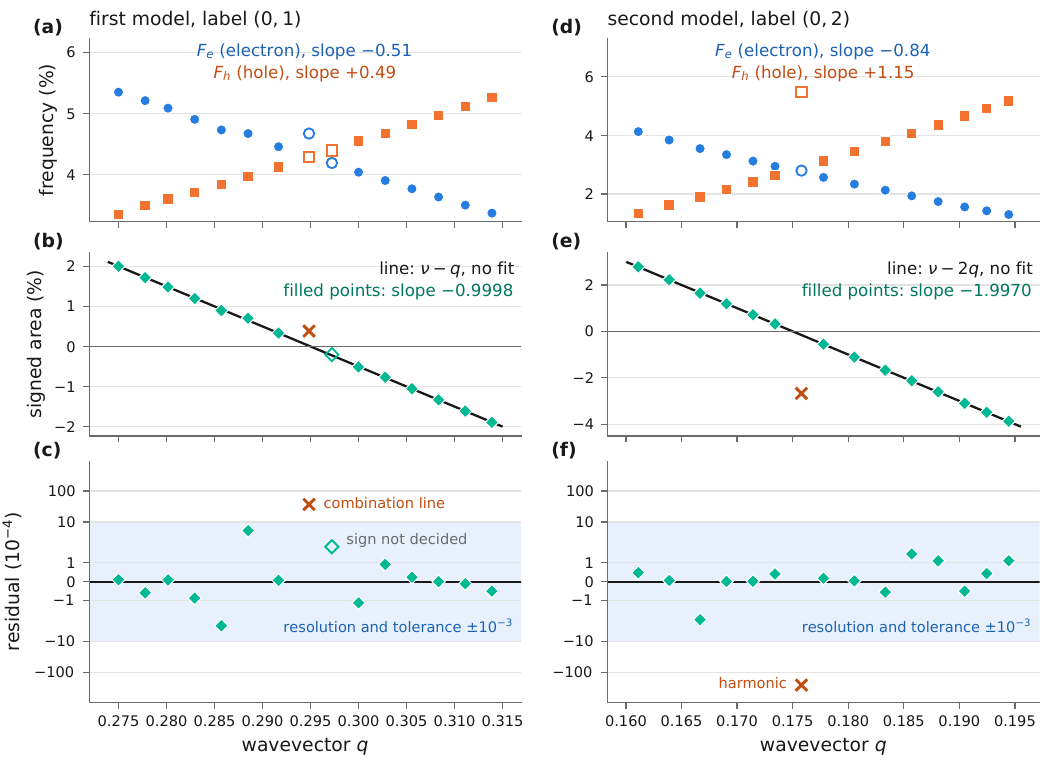}
\caption{Integer slopes emerge in the signed sum, not in the single pockets. Simulated quantum oscillations of the model of Eq.~(\ref{eq:model}); left: $t_y=0.4\,t$, $\lambda=0.6\,t$, $\nu=0.295$; right: $t_y=0.25\,t$, $\lambda=t$, $\nu=0.35$. (a), (d) The two extracted frequencies, in percent of the zone. (b), (e) The signed area $F_e-F_h$ with the lines $\nu-q$ and $\nu-2q$, which have no fitted parameter. (c), (f) Its signed deviation from the line in units of $10^{-4}$ of the zone, on a scale that is linear between $-2$ and 2 and logarithmic beyond; shaded: the nominal resolution $\pm10^{-3}$. Filled symbols: carrier signs decided without use of the rule (End Matter); open symbols and crosses: a pocket or its sign is not decided, or a combination line or a harmonic is picked. Also in Ref.~\cite{Long}.}
\label{fig:bench}
\end{figure*}

\emph{Tests in models.} We simulated quantum oscillations of two metals without interactions on a square lattice [Eq.~(\ref{eq:model}) in the End Matter], at a nominal resolution of $10^{-3}$ of the zone (Fig.~\ref{fig:bench}). At the wavevectors at which the carrier signs are decided, 13 and 14 of 15, the signed area of the two extracted pockets lies on the line of the label, $\nu-q$ in one model and $\nu-2q$ in the other, within $5.3\times10^{-4}$ and $2.0\times10^{-4}$, and least-squares fits give the slopes $-0.9998\pm0.0042$ and $-1.9970\pm0.0020$ (regression standard errors). The single pockets of the first model have the slopes $-0.51$ and $+0.49$. Along the approximants of an irrational wavevector the signed area stays on the line while the number of exact bands at the Fermi level grows from 4 to 83.

We next tested the rule as a predictor. Of 616 Hamiltonians drawn at random, each with two input wavevectors and six targets, 60 passed at both inputs a test for a complete set of orbits that uses no integer, and the counts at their targets were written down, with a slope bound of 4.5, before the spectra there were computed. A check of the inputs against the bound, added by an audit after the test, removes 4 Hamiltonians whose inputs contradict it. Of the other 336 targets, 288 are forced and 48 are left open. An area was found at 211 of the forced targets, and at 205 of these it is the predicted one: 97\% of the resolved and 71\% of the forced predictions. Six fail, and 77 are undecided.

Where the rule predicts, its numbers are those of a straight line through the inputs rounded to their counts; what it adds is the verdict. At the 31 open targets with an area the listed integers contain the area at 29, while the rounded line is wrong at 6, and for the four Hamiltonians that the audit removes the line is wrong at all 20 targets with an area. The limit is the identification of the orbits, not the arithmetic: only one Hamiltonian in ten passes the test at both inputs, and the six failures show how the premise can fail without notice, four with the count of another gap and two with an incomplete set of orbits that passed the test.

With interactions we tested chains: for spinless fermions on two legs with a repulsion of up to $2t$, the density-matrix renormalization group~\cite{TeNPy} places the Fermi point within $7\times10^{-4}$ of the position of the label in 32 of 33 cases at eleven metallic wavevectors~\cite{Long}.

\emph{Relation to existing methods.} In the models above the resolved area that obeys the count is tied to a direct gap that persists along the family, and the branch is the label of that gap. What goes beyond gap labeling is the arithmetic, which needs no gap, Proposition~\ref{prop:sharp}, which assumes none, and the statement of which measured area of a metal carries the label. The rule takes from a band model only a bound on the slope and from Luttinger's count a few exact values. It is not more accurate than a calculation with a known filling; it asks less and states what is forced.

\emph{An experimental test.} The rule can be tested by following the signed sum of the oscillation frequencies, or the Hall number in the regime of long lifetimes~\cite{Long}, while pressure or strain changes the wavevector. For two Farey neighbors and their mediant a completed count obeys $(N_0+N_1)\,g_{\rm med}=N_0g_0+N_1g_1$. A straight line obeys it too, so that it tests the labels only together with the three counts and the slope bound. The rare-earth tritellurides, whose wavevector varies with pressure~\cite{Sacchetti}, are a possible setting. In a single-layer band model~\cite{Chikina} the Hall number is $N_H=8q-2$ holes per bilayer cell for both spins. With the count of the total charge, in multiples of $1/N$, counts at $5/18$ and $2/7$ on this branch would fix $N_H(7/25)=6/25$ for every bound on its slope from 8 to below 15. Bilayer bands from first principles do not support the label of this model, so that the applicability to the material is open~\cite{Long}.

\emph{Conclusion.} Incommensurability weakens Luttinger's count at a single wavevector but need not remove its predictive power along a family of metallic states. Counts at Farey neighbors force integer chord slopes; a bounded rate of change decides when these integers fix further Fermi volumes; and for sharp junctions the geometry of closed orbits gives the integer itself. The premises, a set of resolved orbits that stays complete and regular along the family and, with interactions, a slope bound that is an estimate and not a theorem, are checked in models and not in a material, and the case of finite wave strength without a persistent gap is open. The observable is within reach of experiment: the signed sum of the oscillation frequencies of a density-wave metal, followed while pressure or strain tunes its wavevector.

\begin{acknowledgments}
P.-S.H. is supported by the Department of Mathematics, King's College London.
\end{acknowledgments}

\emph{Data availability.} The programs, the stored numerical runs and the scripts that make the figures will be made openly available with the companion paper~\cite{Long}.

\emph{AI use disclosure.} Claude and GPT were used to assist the exploration, the writing and the simulations. The author takes full responsibility for the content.

\bibliography{letter}

\onecolumngrid
\vspace{1.5em}
\begin{center}\textbf{End Matter}\end{center}
\twocolumngrid
\emph{Proof of Theorem~\ref{thm:main}.} (a) By the count $g(x_i)=a_i/N_i$ with integers $a_i$. Since $x_{i+1}-x_i=1/N_iN_{i+1}$, the line through the two end values has the slope $c=a_{i+1}N_i-a_iN_{i+1}\in\Z$, and $|c|\le K$ by the bound on $g$. With $p_{i+1}N_i-p_iN_{i+1}=1$ its intercept is $c_0=(a_i-cp_i)/N_i=a_ip_{i+1}-a_{i+1}p_i\in\Z$. (b) Let $(c_0,c)$ belong to the segment on the left of $x_i$ and $(c_0',c')$ to the one on its right. Both chords pass through the value at $x_i$, which requires $N_i(c_0'-c_0)=-p_i(c'-c)$. Since $p_i$ and $N_i$ are coprime, $N_i$ divides $c'-c$. By (a) $|c'-c|\le2\lfloor K\rfloor$; if $N_i$ is larger, $c'=c$ and then $c_0'=c_0$. (c) Let $L=1/N_iN_{i+1}$ be the length of a segment and $h(q)=g(q)-c_0-cq$, so that $h$ vanishes at both ends. For $q<q'$ the bound on $g$ gives $-(K+c)(q'-q)\le h(q')-h(q)\le(K-c)(q'-q)$, which confines $h$ to two cones drawn from the ends,
\begin{equation}
h(q)\le\min\big[(K-c)(q-x_i),\,(K+c)(x_{i+1}-q)\big] .
\label{eq:cones}
\end{equation}
The right-hand side is largest where its two arguments are equal, and its value there is $(K^2-c^2)L/2K$. The same argument for $-h$ gives the lower bound. The piecewise-linear function along the edges of the cones obeys the hypotheses and attains the bound.

\emph{Proof of Theorem~\ref{thm:completion}.} The chord takes the value $(a_0+a_1)/(N_0+N_1)$ at the mediant $(p_0+p_1)/(N_0+N_1)$, which is a Farey neighbor of both inputs, because $c_0N+cp$ is linear in $(N,p)$. If the count there is $a_0+a_1+j$ with an integer $j$, the two new chords have the slopes $(a_0+a_1+j)N_0-a_0(N_0+N_1)=c+N_0j$ and $a_1(N_0+N_1)-(a_0+a_1+j)N_1=c-N_1j$, and both are at most $K$ in magnitude by Theorem~\ref{thm:main}(a). The function $f(j)=\max(|c+N_0j|,|c-N_1j|)$ is convex in $j$. It has its minimum $|c|$ at $j=0$, because for either sign of $j$ one of the two entries is $|c|$ plus a positive multiple of $|j|$. Hence $f(j)\ge\min[f(1),f(-1)]=K_{\rm c}$ for every integer $j\ne0$, and $K<K_{\rm c}$ leaves $j=0$ only. For the sign with $jc\ge0$ the value $f(j)$ at $|j|=1$ is $\max(|c|+N_0,\,N_1-|c|)$ and for the other it is $\max(|c|+N_1,\,N_0-|c|)$, so that
\begin{eqnarray}
K_{\rm c}&=&\min\big[\max(|c|+N_0,\,N_1-|c|),\nonumber\\
&&\qquad\max(|c|+N_1,\,N_0-|c|)\big] ,
\label{eq:Kc2}
\end{eqnarray}
which gives the lower bound in Eq.~(\ref{eq:Kc}). With $j=0$ both new chords lie on the old one, with the same $c$. The right-hand side of Eq.~(\ref{eq:Kc2}) does not decrease when $N_0$ or $N_1$ is replaced by $N_0+N_1$, so that the condition $K<K_{\rm c}$ holds on the two new segments as well. Every rational strictly between $x_0$ and $x_1$ is reached from them by a finite number of mediants, a standard property of the Stern-Brocot tree~\cite{HardyWright}. The count at $p/N$ is therefore $c_0N+cp$ if the count holds at $p/N$ and at the mediants on the way to it. For the sharpness, let $j=\pm1$ be the value at which the minimum in Eq.~(\ref{eq:Kc}) is attained. The piecewise-linear function through $a_0/N_0$, $(a_0+a_1+j)/(N_0+N_1)$ and $a_1/N_1$ obeys the count at the three points, and its slopes are at most $K_{\rm c}$ in magnitude.

\emph{Proof of Proposition~\ref{prop:recon}.} The torus $T$ is oriented, and an orbit is oriented with the filled side on its left. An orbit that crosses a gap follows contours of constant energy with the filled side on a fixed side, so that it continues on the other sheet in the direction of that sheet. By (C1) the orbits are thus oriented curves that coincide with the exact sheets outside the disks, and by (C2) each orbit $\gamma$ lifts to a closed curve in the plane. Its winding number, summed over the copies of $\mathbf k$, is an integer function $w_\gamma(\mathbf k)$ on $T$, which is locally constant off the orbit, has the signed area of the orbit as its average and counts a self-intersecting orbit with its multiplicity. Outside the disks $m-\sum_\gamma w_\gamma$ has no jump, because every arc belongs to exactly one orbit, so that across it $m$ and the winding number of that one orbit rise by one to the left. The complement of disjoint disks in $T$ is connected, and the difference is one integer $M$ there. Let $\tilde m=M+\sum_\gamma w_\gamma$, and let $\langle\,\cdot\,\rangle$ be the average over $T$. With $A_\gamma=\langle w_\gamma\rangle$, $N\nu=\langle m\rangle=M+\sum_\gamma A_\gamma+\langle m-\tilde m\rangle$, and by (C3) $V=\sum_\gamma A_\gamma/N$, so that $\nu-V=M/N+\langle m-\tilde m\rangle/N$. Since $m=\tilde m$ outside the disks, the last term is at most the sum of the averages of $|m-\tilde m|$ over the disks, divided by $N$, which is Eq.~(\ref{eq:prop}).

\emph{Setting of Proposition~\ref{prop:sharp}.} Let $F$ be the Fermi contour without the wave in the extended zone, finitely many smooth periodic curves, which at fixed filling does not depend on $q$, and $\mathbf Q=q\,\mathbf G_x$ the wavevector. A junction of order $j$ is a pair of points $\mathbf k$ and $\mathbf k+j\mathbf Q$ of $F$. At a retained junction an orbit that reaches one of the two points continues from the other; all other junctions are erased. An orbit is thus a cyclic sequence of oriented arcs of $F$ joined by jumps of signed order. If no point of $F$ belongs to two retained junctions, every arc has one successor and one predecessor, and the orbits are all the cycles of this rule: every oriented arc of $F$ belongs to exactly one orbit. Moving arc $i$ by $-n_i\mathbf Q$, where $n_i$ is the sum of the orders of the jumps before it, gives a continuous curve, the lifted orbit. The orbit is \emph{closed} if this curve returns to its starting point in the extended zone, and $V(q)$ is the sum of the signed areas of the lifted orbits in units of the zone. The retained junctions are finitely many transverse crossings of $F$ with its translates, followed continuously in $q$, so that their points move differentiably with $q$.

\begin{proposition}[slope from the orbits at sharp junctions]
\label{prop:sharp}
Let $U$ be an open interval of $q$ on which (i) every orbit is closed, (ii) no retained junction appears or disappears, and (iii) no point of $F$ belongs to two retained junctions. Then for every $q$ in $U$, rational or not,
Eq.~(\ref{eq:sharp}) holds with integers $c_0$ and $c$, where $\Delta y_i$ is the height that arc $i$ climbs, in units of $G_y$.
\end{proposition}

\emph{Proof of Proposition~\ref{prop:sharp}.} \emph{Closure.} After one turn a lifted orbit ends at its starting point displaced by a reciprocal vector minus $J\mathbf Q$, where $J=\sum_lj_l$ is the sum of the orders $j_l$ of its jumps. By (ii) the reciprocal vector is the same on all of $U$, so that by (i) it vanishes and $J=0$. \emph{Slope of one orbit.} If the points of a closed, piecewise smooth curve move with a velocity $\mathbf v$ that is continuous along the curve, its signed area $A=\oint x\,dy$ changes at the rate $\oint(v_x\,dy-v_y\,dx)$; the end terms of the partial integration cancel in pairs at the corners. On arc $i$ of a lifted orbit $\mathbf v$ is the rigid displacement $-n_iG_x\hat{\mathbf x}$ per unit of $q$, since $F$ does not move, plus a sliding along the arc, which is tangential and drops out of the integrand. It is continuous at a jump, because the two arcs that meet there end at the same junction point, which moves differentiably with $q$. Hence, in units of the zone, $dA/dq=-\sum_in_i\Delta y_i$. \emph{Summation by parts.} With $y_l$ the height of the lifted orbit at jump $l$, $n_i=\sum_{l<i}j_l$ gives $dA/dq=-\sum_lj_l(y_{\rm end}-y_l)=\sum_lj_ly_l$, because $J=0$. \emph{Pairs.} By (iii) and the completeness of the set of orbits, the two points of a retained junction are each passed once, with the jumps $+j$ and $-j$. Their heights are equal modulo one zone height, because the wave has no component along $y$, and their two terms add up to $j$ times an integer. The sum over all orbits, $-c$, is an integer, and by (ii) it is constant on $U$. \emph{The constant.} At $q=p/N$ in $U$ every arc of the folded contour belongs to one orbit, so that the number of filled copies of the band at a point of the reduced zone minus the sum of the winding numbers of the lifted orbits is one integer $M$, and $\nu-V=M/N$, which is the count of Proposition~\ref{prop:recon} without a mismatch. With $c$ an integer, $Nc_0$ is an integer for every denominator $N$ that occurs in $U$. An open interval contains two Farey neighbors, whose denominators are coprime, so that $c_0$ is an integer.

\emph{Models and extraction of the areas.} The models of Fig.~\ref{fig:bench} are
\begin{eqnarray}
H&=&-\sum_{\mathbf r}\big(t\,c^\dagger_{\mathbf r+\hat x}c_{\mathbf r}+t_y\,c^\dagger_{\mathbf r+\hat y}c_{\mathbf r}+{\rm H.c.}\big)\nonumber\\
&&+\lambda\sum_{\mathbf r}\cos(2\pi qx)\,c^\dagger_{\mathbf r}c_{\mathbf r} ,
\label{eq:model}
\end{eqnarray}
with spinless fermions at the filling $\nu$. In a field with the flux $\varphi$ per plaquette the density of states is computed on a chain along $x$ of 24\,000 sites with a broadening of $0.003\,t$, for $1/\varphi$ from 150 to 1150 in steps of 0.5; the inverse of this range is the nominal resolution $10^{-3}$. After subtraction of a polynomial of degree four in $1/\varphi$ and multiplication by a Hann window, the frequencies are the maxima of the Fourier transform, and the pockets are the two strongest lines that pass a test for second harmonics. The sign of a line is decided, without the rule, by the direction in which it shifts when the chemical potential is raised by $0.01\,t$: an orbit that encloses filled states grows.

\emph{Further numbers.} The registered outcome without the check of the inputs was 207 of 213 resolved predictions. Resampling whole Hamiltonians gives a 95\% interval from 93.8\% to 99.5\% for the share of 97\%. A straight line through the unrounded input areas is right at 199 of the 211 targets. In a rereading of the benchmark with normal errors on both inputs, fixed before its run (1000 sets for each width), a reader that keeps every count within three standard deviations and predicts only where the kept counts leave one integer retains on average 208 to 210 of the 211 predictions for widths from 0.001 to 0.02, with 96.9\% to 97.6\% of them right, while the line is right at 39\% at the width 0.002. From that width on the reader also accepts most of the 11 Hamiltonians whose areas are no counts~\cite{Long}. In 169 band structures with uncertain parameters the area at $q=0.30$ ranges from $-3.2\%$ to $+2.1\%$ of the zone, while their slopes, with two counts, leave one integer at nine of ten targets~\cite{Long}.

\end{document}